CENTRALE LYON

LTDS
Tribologie et Dynamique des Systèmes

# Modeling nonlinear rotor-stator interactions under high-energy axial contact: effects of temperature, wear, and viscoplasticity.

S. Pontonnier[1], S. Quaegebeur[1], F. Thouverez[1], P. Almeida[2]

## ABSTRACT

This study focuses on the dynamics of a high-speed rotating disk in axial contact with a fixed pin. In a previous work, the authors proposed a semi-analytical model that included various physics but assumed linear elasticity. This paper forgoes this hypothesis and proposes an algorithm with viscoplasticity through Johnson-Cook constitutive law. This new methodology is applied to an academic setup. Numerical simulations show that viscoplasticity has a more significant impact on the final position of the pin interface compared to mechanical wear, also it significantly reduces turbine oscillations. This leads to a decrease in frictional heat flux, ultimately resulting in a lower pin surface temperature.

## Keywords

Thermomechanics, Nonlinearity, Impacts dynamics, Wear, Viscoplasticity, Turbomachinery.

1 - Ecole Centrale de Lyon, Laboratoire de Tribologie et Dynamique des Systèmes, UMR CNRS 5513, 36 avenue Guy de Collongue, Ecully, 69134, France
2 - Safran Helicopter Engines, Avenue Joseph Szydlowski, Bordes, 64510, France

CENTRALE LYON

LTDS
Tribologie et Dynamique des Systèmes

# Modélisation de l’interaction non-linéaire rotor-stator en contact axial à haute énergie : effets de la température, de l’usure et de la viscoplasticité.

S. Pontonnier[1], S. Quaegebeur[1], F. Thouverez[1], P. Almeida[2]

## Résumé

Cette étude porte sur la dynamique d’un disque tournant à grande vitesse et amené en contact axial avec un pion fixe. Dans un précédent travail, les auteurs ont proposé un modèle semi-analytique intégrant différents phénomènes physiques, tout en supposant un comportement élastique linéaire. Cet article propose un algorithme prenant en compte la viscoplasticité à travers la loi de comportement de Johnson-Cook. Cette nouvelle méthodologie est appliquée à une configuration académique. Les simulations numériques montrent que la viscoplasticité a une influence plus importante que l’usure mécanique sur la position finale de l’interface de contact du pion. Elle entraîne également une réduction significative des oscillations de la turbine. Cela conduit à une diminution du flux thermique généré par frottement et, par conséquent, à une baisse de la température de surface du pion.

**Mots-clés**
Thermomécanique, Non-linéarités, Dynamique non régulière, Usure, viscoplasticité, Turbomachines

1 - Ecole Centrale de Lyon, Laboratoire de Tribologie et Dynamique des Systèmes, UMR CNRS 5513, 36 avenue Guy de Collongue, Ecully, 69134, France
2 - Safran Helicopter Engines, Avenue Joseph Szydlowski, Bordes, 64510, France

# 1 INTRODUCTION

Turboshaft engines are commonly used in aircraft propulsion. Due to their extreme operating conditions and their critical importance, the design of such engines is highly complex. In some situations, uncoupling between the power turbine and the compressor stage can occur. This loss of load usually results in blade tangling (1), or in either radial (2) or axial (3,4) rotor-stator contact interactions. The latter will be the focus of this paper. Capozzi *et al.* (5) developed a three dimensions finite element model of this interaction using LS-DYNA software. The model incorporated impact dynamics, viscoplastic behavior, a friction coefficient dependent on sliding speed and time varying rotational. Rojo *et al.* (4) improved upon this model by including thermomechanical coupling, highlighting the importance of temperature dependent material properties. Using these models, Psarra (5) developed generic wear maps allowing to compute the wear depth based on the loading and the rotation speed. Recently, Eryilmaz *et al.* (6) developed an analytical model to compute the wear depth in rotor stator interaction in permanent contact only considering melting. Finally, Pontonnier *et al.* (7) presented a semi-analytical methodology with the goal of modeling the complete interaction restricted to temperatures below the melting point. This methodology embedded impact dynamics, adhesive wear, turbine’s nonlinear dynamics and temperature dependent material properties. The present paper improves this methodology by incorporating viscoplastic behavior. The transient nonsmooth interaction is handled using the Moreau-Jean scheme (8,9). Because of interface rubbing, mechanical wear and heat generation occur at the interface. The wear is accounted for using an energetic approach (10) and friction is modeled using Coulomb’s law with a constant friction coefficient. Perfect thermal contact hypothesis is assumed. The contacting solids do not equally share the friction heat flux (10, 11), thus a heat partition factor is used provided by Charron’s law. Finally, viscoplastic behavior is including within the methodology through the Johnson-Cook constitutive model (11). Plastic terms are computed using a uni-axial Euler backward scheme. First, the relevant governing equations of each physics are introduced in section 2. Numerical algorithms and validation of the plasticity implementation are then provided in section 3. Finally, in section 4, the full methodology is applied to an academic configuration in order to investigate the influence of viscoplastic behavior on rotor-stator interaction.

# 2 GOVERNING EQUATIONS

The proposed methodology is built within the small strain hypothesis. Therefore, the strain $\boldsymbol{\epsilon}$ can be decomposed into a plastic contribution $\boldsymbol{\epsilon}_p$, an elastic one $\boldsymbol{\epsilon}_e$ and a thermal part according to the relation

$$\boldsymbol{\epsilon} = \boldsymbol{\epsilon}_p + \boldsymbol{\epsilon}_e + \alpha_{\text{th}}(T)T\mathbf{I}. \tag{1}$$

with $\alpha_{th}$ the thermal expansion coefficient, $\mathbf{I}$ the identity matrix and $\boldsymbol{T}$ the relative temperature $T = T_{\text{real}} - T_{\mathbf{0}}$. Here, $T_{\mathbf{0}}$ and $T_{\text{real}}$ respectively refer to the initial and to the absolute temperature.

## 2.1 Mechanical equilibrium for viscoplastic solid

The mechanical interaction between two solids $\mathfrak{D}_1$ and $\mathfrak{D}_2$, sharing a contact interface $\mathcal{S}_c$, is described by

$$\nabla . \boldsymbol{\sigma}_{\boldsymbol{i}} + \boldsymbol{f}_{\text{vol}} = \rho_i \, \ddot{\boldsymbol{u}}_i \text{ in } \mathfrak{D}_i, \tag{2}$$

and

$$\boldsymbol{\sigma}_{\mathbf{1}} \boldsymbol{n}_{\mathbf{1}} = -\boldsymbol{\sigma}_{\mathbf{2}} \boldsymbol{n}_{\mathbf{2}} = -\boldsymbol{p} \text{ on } \mathcal{S}_c. \tag{3}$$

The stress field is noted $\boldsymbol{\sigma}_{\boldsymbol{i}}$, $\boldsymbol{u}_{\boldsymbol{i}}$ is the displacement vector, $\boldsymbol{f}_{\text{vol}}$ refers to the volumic load vector and $\rho_i$ is the volumic mass. Equation (2) represents the mechanical equilibrium within the solid $\mathfrak{D}_i$ whereas Eq. (3) describes the boundary condition at the contact interface. In the aforementioned equations, $\boldsymbol{n}_{\boldsymbol{i}}$ refers to the outward normal of $\mathfrak{D}_i$ and $\boldsymbol{p}$ is the contact pressure vector. Substituting $\boldsymbol{\sigma}_{\boldsymbol{i}}$ by its expression from Hooke’s law in thermoelasticity, Eq. (2) becomes

$$\nabla . \boldsymbol{H}(T_i) : \left( (\boldsymbol{\epsilon}_i - \boldsymbol{\epsilon}_{p,i}) - \alpha_{\text{th},i}(T_i) T_{\boldsymbol{i}} \mathbf{I} \right) + \boldsymbol{f}_{\text{vol}} = \rho_i \ddot{\boldsymbol{u}}_i \text{ in } \mathfrak{D}_i, \tag{4}$$

with $\boldsymbol{H}$ the elasticity matrix from Hooke’s law.

## 2.2 Heat equation in a viscoplastic solid

In this paper, coupled thermoviscoplastic behavior is considered. The temperature range of the stator component is expected to be large thus nonlinear heat equation (12) is used

$$\rho_i C_{p,i}(T_i)\dot{T}_i = \boldsymbol{\sigma_i} : \dot{\boldsymbol{\epsilon}}_{p,i} - R(\kappa_i, T_i)\,\dot{\kappa}_i - \nabla.(\lambda_i(T_i)\nabla T_i) \text{ in } \mathfrak{D}_i, \tag{5}$$

where $C_{p,i}$ refers to the heat capacity, $\lambda_i$ is the heat conductivity, $R(\kappa_i)$ is the isotropic hardening term and $\kappa_i$ denotes the cumulative plastic strain. These terms are temperature dependent. For better readability, this dependency is omitted afterward. The thermoelastic coupling term and the thermoplastic term are omitted in Eq. (5). The first one is only significant for mesoscopic systems while the second is usually negligible compared to plastic dissipation (12). On $\mathcal{S}_c$, a heat flux $q_{\text{cont}}$ is generated and inequally flows into both contacting solids. This flux is partitionned through a heat partition factor $\alpha$ that is material property dependent (13) and given as

$$\alpha = \frac{\xi_1}{\xi_1+\xi_2}, \tag{6}$$

with $\xi_i = \sqrt{\rho_i C_{p,i} \lambda_i}$. Thus, the heat fluxes flowing into $\mathfrak{D}_1$ and $\mathfrak{D}_2$ are written

$$q_1 = \alpha q_{\text{cont}}, \qquad q_2 = (1 - \alpha) q_{\text{cont}}, \tag{7}$$

with $q_{\text{cont}} = \mu v_{\text{s}} p_{\text{n}}$. The quantities $\mu$, $v_{\text{s}}$, $p_{\text{n}}$ refer to the friction coefficient, the relative sliding velocity and the normal contact pressure respectively.

## 2.3 Supplementary relations in viscoplasticity

For any solid $\mathcal{D}$[a], its elastic region $\mathcal{T}^{el}$ is delimited by a yield function $f_{\text{y}}$ and plastic strains occur solely when the stress in the solid lies outside $\mathcal{T}^{el}$, i.e., $f_{\text{y}}(\boldsymbol{\sigma}) > 0$. In this paper, viscoplasticity with isotropic hardening is considered (14). The solid must plastically deform to satisfy the following relation

$$f_{\text{y}}(\boldsymbol{\sigma}) - \sigma_\nu = \sigma_{\text{eq}}(\boldsymbol{\sigma}) - \left(\sigma_{\text{y}} + \sigma_\nu\right) = 0. \tag{8}$$

In Eq. (8), $\sigma_\nu$ represents the viscous stress that is dissipated by heat during plastic transformation and $\sigma_{\text{y}}$ is the yield stress including hardening effect. Viscoplastic behavior is modeled through the Johnson-Cook constitutive model (11), thus $\sigma_\nu$ and $\sigma_{\text{y}}$ depend on temperature and cumulative plastic strain and are given as

$$\sigma_{\text{y}}(T, \kappa) = \left(\sigma_{\text{y0}} + R(\kappa)\right)(1 - T^{*m}), \tag{9}$$

$$\sigma_\nu(T, \kappa, \dot{\kappa}) = \sigma_{\text{y}}(T, \kappa) C \ln(\dot{\kappa^*}), \tag{10}$$

Injecting Eq. (9) and Eq. (10) in Eq. (8) provides the expression of the yield function associated with Johnson-Cook constitutive model

$$f_{\text{y}}(\boldsymbol{\sigma}, T, \kappa, \dot{\kappa})\text{[b]} = \sigma_{\text{eq}}(\boldsymbol{\sigma}) - \left(\sigma_{\text{y0}} + R(\kappa)\right)(1 + C \ln(\dot{\kappa^*}))(1 - T^{*m}), \tag{11}$$

with

$$R(\kappa) = B\kappa^\eta, \; \dot{\kappa^*} = \frac{\dot{\kappa}}{\dot{\kappa}_0} \text{ and } T^* = \frac{T - T_0}{T_{\text{m}} - T_0}.$$

Parameters $B, \eta, m, C, \dot{\kappa}_0$ and $\sigma_{\text{y0}}$ are obtained by experiments at the reference temperature $T_0$ and $T_{\text{m}}$ denotes the melting point. The equivalent stress $\sigma_{\text{eq}}(\boldsymbol{\sigma})$ is computed using the von Mises expression.

[a] $\mathcal{D}_1$ or $\mathcal{D}_2$

[b] To enhanced readability, the dependencies are omitted in the rest of the paper.

### 2.4 Adhesive wear

Because of rubbing interaction between the contacting solids, wear occurs at $\mathcal{S}_c$. The normal wear rate $\dot{w}$ is modeled with an energetic approach (10) which states

$$\dot{w} = \kappa_{en} \mu p_{\mathrm{n}} |v_{\mathrm{s}}|, \tag{12}$$

where $\kappa_{en}$ is the energy wear factor, which correlates the dissipated energy in the contact to the wear depth, obtained by experiments.

## 3 NUMERICAL ALGORITHMS

### 3.1 Numerical implementation of viscoplastic behavior

In this paper, the studied viscoplastic solid is assumed to be uniaxial and a backward Euler method is employed to compute plastic strain and stress (14). Firstly, a trial stress state is computed assuming a pure elastic deformation increment $\Delta\epsilon_{n+1}$ (with $\epsilon = \epsilon_e + \epsilon_p$)

$$\sigma^{\mathrm{trial}} = \sigma_n + E\Delta\epsilon_{n+1}, \tag{13}$$

with $E$ the young modulus and $n$ the time index. The stress, the plastic and elastic strains and the cumulative plastic strain are updated (14) according to

$$\sigma_{n+1} = \sigma^{\mathrm{trial}} - E\Lambda \ \mathrm{sgn}\left(\sigma^{\mathrm{trial}}\right), \tag{14}$$

$$\epsilon_{p,n+1} = \epsilon_{p,n} + \Lambda \mathrm{sgn}\left(\sigma^{\mathrm{trial}}\right), \tag{15}$$

$$\epsilon_{e,n+1} = \epsilon_{e,n} + \left(\Delta\epsilon_{n+1} - \Lambda \, \mathrm{sgn}\left(\sigma^{\mathrm{trial}}\right)\right), \tag{16}$$

$$\kappa_{n+1} = \kappa_n + \Lambda . \tag{17}$$

If $f_{\mathrm{y}} > 0$, then Eq. (11) must be solved. Injecting Eq. (14) and Eq. (17) in Eq. (11), it results

$$f_{\mathrm{y}} = \left|\sigma^{\mathrm{trial}} - E\Lambda \mathrm{sgn}\left(\sigma^{\mathrm{trial}}\right)\right| - \left(\sigma_{\mathrm{y}0} + B(\kappa_n + \Lambda)^{\eta}\right)\left(1 - T^{*m}\right)\left(1 + C\ln\left(\frac{\Lambda}{dt\ \dot{\kappa}_0}\right)\right) = 0, \tag{18}$$

where $\mathrm{sgn}()$ refers to the sign function and $\Lambda$ is the plastic multiplier. The equation being nonlinear, a Newton procedure is used with the iteration counter $^i$, providing

$$\Lambda^{i+1} = \Lambda^i - \frac{{f_{\mathrm{y}}}^i}{\nabla_\Lambda {f_{\mathrm{y}}}^i} . \tag{19}$$

### 3.2 Transient integrator for nonsmooth interactions

Moreau-Jean algorithm has demonstrated its efficiency in similar study (15), therefore it is employed here to solve the transient interaction. Contact is modeled with Signorini’s unilateral conditions

$$0 \leq v_{\mathrm{imp}}^{+} + e v_{\mathrm{imp}}^{-} \perp \Lambda_{\mathrm{MJ}} \geq 0, \tag{20}$$

where $v_{\mathrm{imp}}^{+}$, $v_{\mathrm{imp}}^{-}$ are the normal velocities after and before impact, $e$ is the restitution coefficient of Newton impact law and $\Lambda_{\mathrm{MJ}}$ is a Lagrange multiplier. However, as the correction is made at the velocity level, residual penetrations can occur. In this paper, the version proposed by Acary (16) is employed. He introduced a supplementary multiplier, $\kappa_{\mathrm{MJ}}$, at the displacement level to ensure no penetration. The equation to be solved is

$$\int_{(t_n,t_{n+1}]} \boldsymbol{M}(\boldsymbol{q})dv + \int_{t_n}^{t_{n+1}} \boldsymbol{f}_{\mathrm{int}} \, dt = \int_{(t_n,t_{n+1}]} d\boldsymbol{f}_{\mathrm{cont}}, \tag{21}$$

where $dv$, $d\boldsymbol{f}_{\mathrm{cont}}$ are differential measures, $\boldsymbol{q}$ contains the unknowns of the problem and

$$\boldsymbol{f}_{\mathrm{int}} = \boldsymbol{C}(\boldsymbol{q}, \dot{\boldsymbol{q}})\dot{\boldsymbol{q}} + \boldsymbol{K}(\boldsymbol{q}, \dot{\boldsymbol{q}})\boldsymbol{q} - \boldsymbol{f}(\boldsymbol{q}, \dot{\boldsymbol{q}}). \tag{22}$$

In Eq. (21) and Eq. (22), the terms $\boldsymbol{M}$, $\boldsymbol{K}$ and $\boldsymbol{C}$ refer to the mass, the stiffness and the damping matrices respectively. The term $\boldsymbol{f}$ denotes the loading vector defined as

$$\boldsymbol{f} = \boldsymbol{f}_{\text{ext}}(\boldsymbol{q}, \dot{\boldsymbol{q}}) + \boldsymbol{f}_p(\boldsymbol{q}, \dot{\boldsymbol{q}}), \tag{23}$$

with $\boldsymbol{f}_p$ an additional loading term resulting from plastic deformation (17). These terms are obtained after discretizing Eq. (4) with the finite element method. The $\theta$-method is employed to perfom the time integration providing

$$\begin{cases} \boldsymbol{M}_{n+\theta}\,(\dot{\boldsymbol{q}}_{n+1} - \dot{\boldsymbol{q}}_n) + \Delta t \boldsymbol{f}_{\text{int},\boldsymbol{n+\theta}} = \boldsymbol{C}_{N\Lambda,\text{n}+1} \Lambda_{MJ,n+1}, \\ \boldsymbol{q}_{n+1} = \boldsymbol{q}_n + \Delta t \dot{\boldsymbol{q}}_{n+\theta} + \boldsymbol{C}_{N,\text{n}+1} \kappa_{MJ,n+1}, \end{cases} \tag{24}$$

$\boldsymbol{C}_{N\Lambda}$ and $\boldsymbol{C}_N$ are the constraints vectors. The details of the resolution are not provided here for brevity consideration and the reader is referred to (16) for full details. Note that viscoplasticity is solved within the Moreau-Jean algorithm.

### 3.3 Test case: Taylor test

As mentioned in the introduction, the present work is an extension of (7) to account for viscoplasticity. In this section, a test case is proposed to ensure that this new feature is correctly implemented. A free pin is considered with dimensions provided in Table 1, and a rigid wall is located $1.10^{-3}$ m ahead. The pin is given an initial velocity of $50$ m/s, in the direction of the wall. The material properties here employed are those of Table 2. Simulation is run for $4.10^{-5}$ s and compared against LS-DYNA calculation (which is here considered to be the reference solution).

**Table 1: Geometric properties.**

| Component | Length (m) | Outer radius (m) | Inner radius (m) |
| --- | --- | --- | --- |
| Shaft | 0.11 | 0.02 | - |
| Disk | 0.03 | 0.08 | 0.02 |
| Pin | 0.01 | 0.004 | - |

**Table 2: Material properties.**

| $\rho$ $(\text{kg.m}^{-3})$ | $E$ Pa | $\lambda(\text{W.m}^{-1}.\text{K}^{-1})$ | $C_p$ $(\text{J.kg}^{-1}.\text{K}^{-1})$ | $\alpha_{th}(\text{K}^{-1})$ | $T_m(\text{K})$ |
| --- | --- | --- | --- | --- | --- |
| 8220 | $202.48.10^9 + 2.57.10^6T - 52098T^2$ | $3.17 + 0.023T - 4.9.0^{-6}T^2$ | $359.34 + 0.22T$ | $8.69.10^{-9} + 1.026.10^{-6}T$ | $1400$ |

**Table 3: Johnson-Cook parameters.**

| $\sigma_{y0}$ (Pa) | $B$ (Pa) | $C$ | $\eta$ | $m$ |
| --- | --- | --- | --- | --- |
| $1150.10^6$ | $1305.10^6$ | $0.0075$ | $0.6$ | $1.3$ |

The strain and the stress are displayed in Figure 1 for four arbitrarily chosen times $t_1 = 2.04.10^{-5}$s, $t_2 = 2.4.10^{-5}$s, $t_3 = 2.6.10^{-5}$s and $t_4 = 3.2.10^{-5}$s. Overall the results of the proposed algorithm and the reference match very well. A slight temporal shift is observed for the stress field in Figure 1.b. Another slight difference is observed for the strain field. Indeed, close to the contact interface (located at $x = 0$), a small gap exists between the results. These observations can be attributed to differences in the contact handling methods employed between LS-DYNA and the proposed algorithm. Although those slight differences exist at this specific location, the rest of the results are almost identical which gives trust in the proposed methodology.

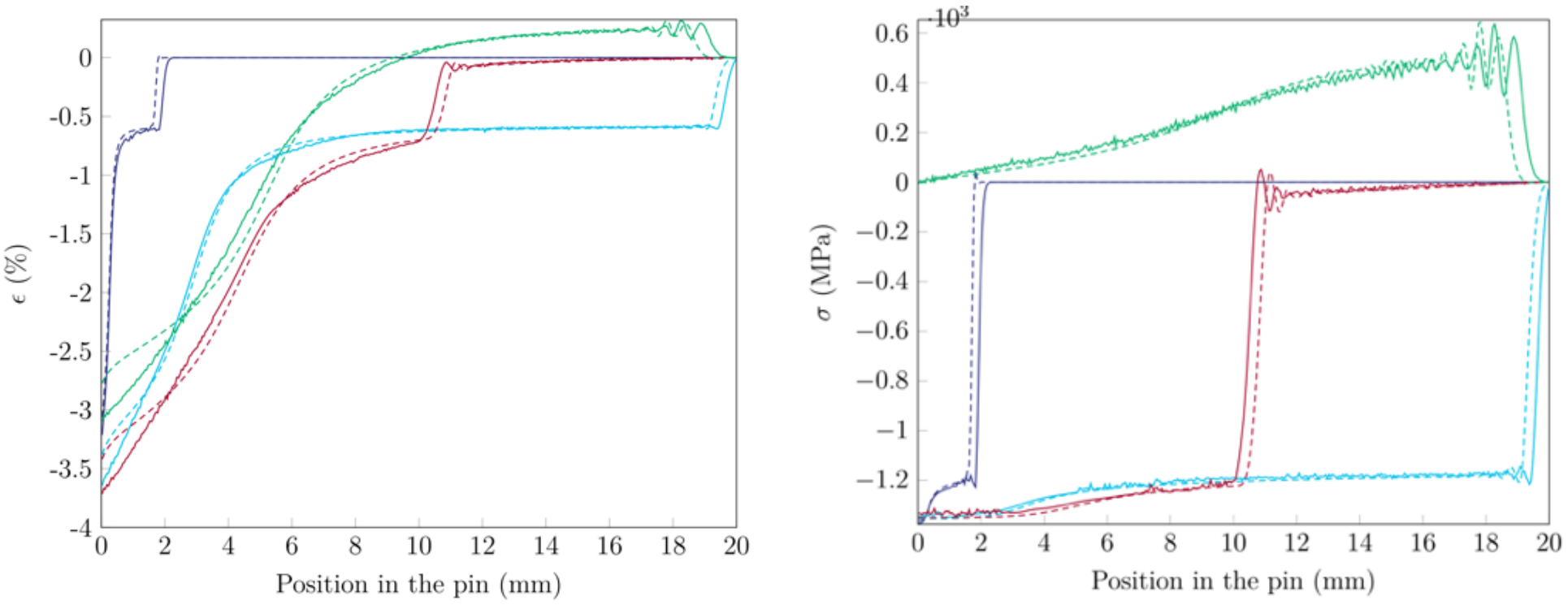

**a: Strain along the pin.**

**b: Stress along the pin.**

**Figure 1: Strain and stress in the pin for four arbitrarily chosen times. (blue) $t_1$, (cyan) $t_2$ , (red) $t_3$ , (green) $t_4$ ,(--) LS-DYNA, ( - ) Developed code.**

# 4 APPLICATION TO AN ACADEMIC CASE

## 4.1 Description of the configuration

The aforementioned methodology is now applied to an academic configuration schematized in Figure 2. It is composed of a turbine (shaft and disk) free to move axially and a clamped pin distant from the rotor disk by an initial distance $g_0 = 10^{-3}$ m (geometric properties are provided in Table 1). Bearings, modeled by dampers ($c_b = 10^2 \text{N.m}^{-1}\text{.s}^{-1}$) and springs ($k_b = 10^7 \text{N.m}^{-1}$) in the directions $\vec{Y}$ and $\vec{Z}$, are supporting the rotor shaft at its extremities. A spring $k_s$ of $1 \text{ N.m}^{-1}$ is added along $\vec{X}$, at the rear extremity of the shaft to prevent insufficient axial rigidity. The rotor disk is assumed to be purely rigid, localized at $l = 0.06$ m, and rotates at an initial velocity $\Omega_0 = 2000$ rpm. It is also submitted to constant aerodynamic loading composed of an axial force $F_{aer} = 4500$ N, which brings the disk into contact with the pin, and a driving torque $C_{aer} = 20$ N.m, which accelerates the rotor disk. The pin, at $y_{pin} = -z_{pin} = 0.028$ m is assumed to have an elastoviscoplastic behavior whereas the rotor shaft solely behaves elastically. They are respectively modeled using the finite element method with bar elements for the pin and Timoshenko beams (18) for the rotor shaft. Inconel 718 has been chosen for both the turbine and the pin and its properties are shown in Table 2. These data have been obtained by interpolating the values provided in (19) and (20) .

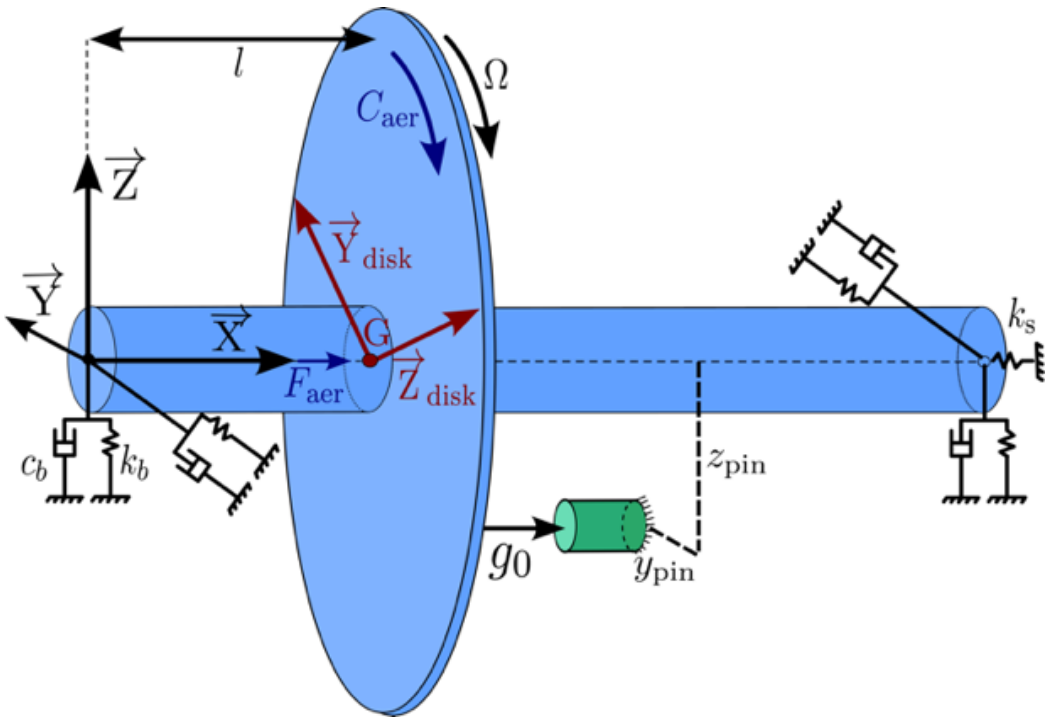

**Figure 2: Academic configuration.**

Also, Johnson-Cook parameters were taken from (4) , they are provided in Table 3. Computations are carried out for $10.10^{-3}$ s, starting from an initial temperature $T_0 = 298$ K with a constant friction coefficient $\mu = 0.1$ and a wear coefficient of $\kappa_{en} = 3.86.10^{-12}$ $Pa^{-1}$. The gap function, constraints vectors, turbine matrices and global system matrices are not recalled here for brevity but are provided in (7). In the rest of this paper, the pin free extremity will be referred to as $I_{\text{pin}}$ and its normal projection on the disk surface will be denoted $I_{\text{disk}}$. When contact occurs, $I_{\text{pin}}$ and $I_{\text{disk}}$ are coincident.

## 4.2 Results

To investigate the effect of viscoplasticity on the rotor-stator interaction, two models are compared. In the first one, referred to as model 1, all aforementioned physics are included whereas in the second, denoted model 2, viscoplastic behavior is not considered. The total strains obtained with models 1 and 2 are presented in Figure 3. The *y*-axis corresponds to time and the *x*-axis refers to the axial position along the pin, zero being the position of the contact interface ($I_{\text{pin}}$).

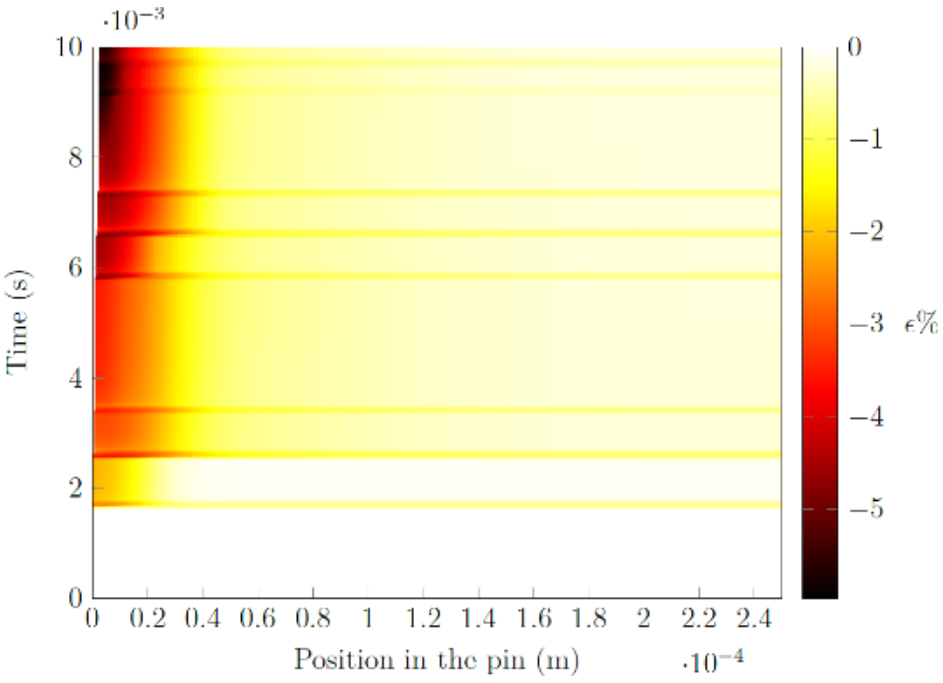

**a: Model 1.**

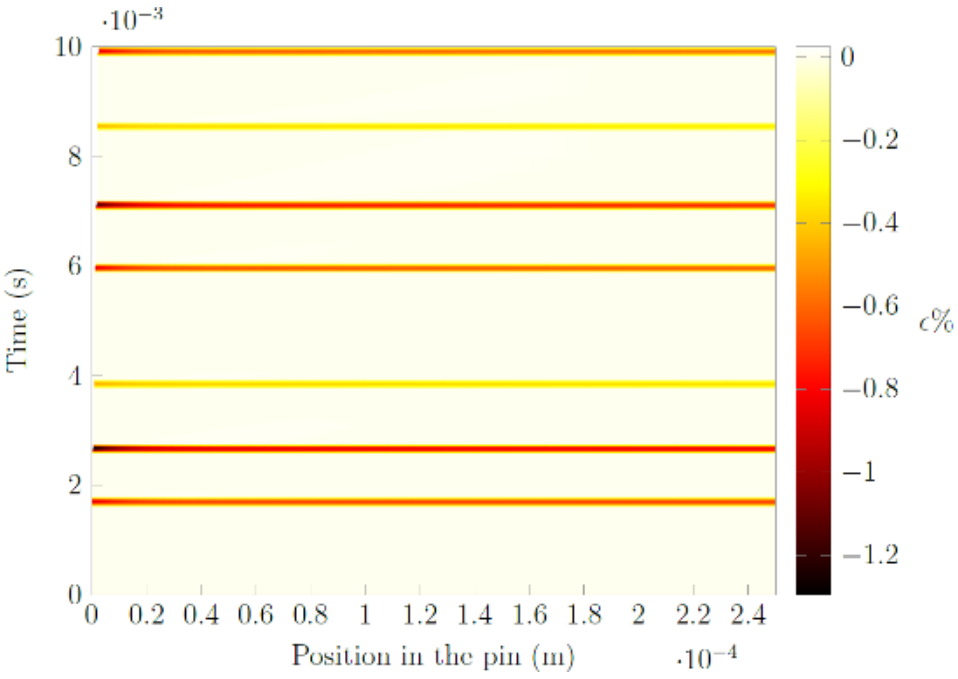

**b: Model 2.**

**Figure 3: Total strain in the extremity region of the pin during the interaction.**

The strain fields obtained with both models show important differences. Indeed, with model 2, the strains are close to zero between impacts whereas permanent strains appear with model 1. Moreover, the maximum strains are located in a confined region near the contact interface in Figure 3.a which is not the case with pure elastic behavior. Finally, the strains are larger when considering viscoplasticity than with the pure elastic model. In order to exhibit the effect of viscoplasticity on the whole dynamics, the displacements of $I_{\text{disk}}$ and $I_{\text{pin}}$ are compared and presented in Figure 4. With the inclusion of viscoplastic behavior, the curves in Figure 4.b show a permanent shift of $2.44.10^{-5}$m, resulting from plastic deformations. Furthermore, the curves of Figure 4.a display significant difference. Indeed, the amplitudes of the blue curve are higher than those of the red curve which demonstrates the damping effect due to viscoplasticity. This damping effect is highlighted by the evolution of the gap provided in Figure 4.c, where the rebounds amplitudes are much smaller in model 1.

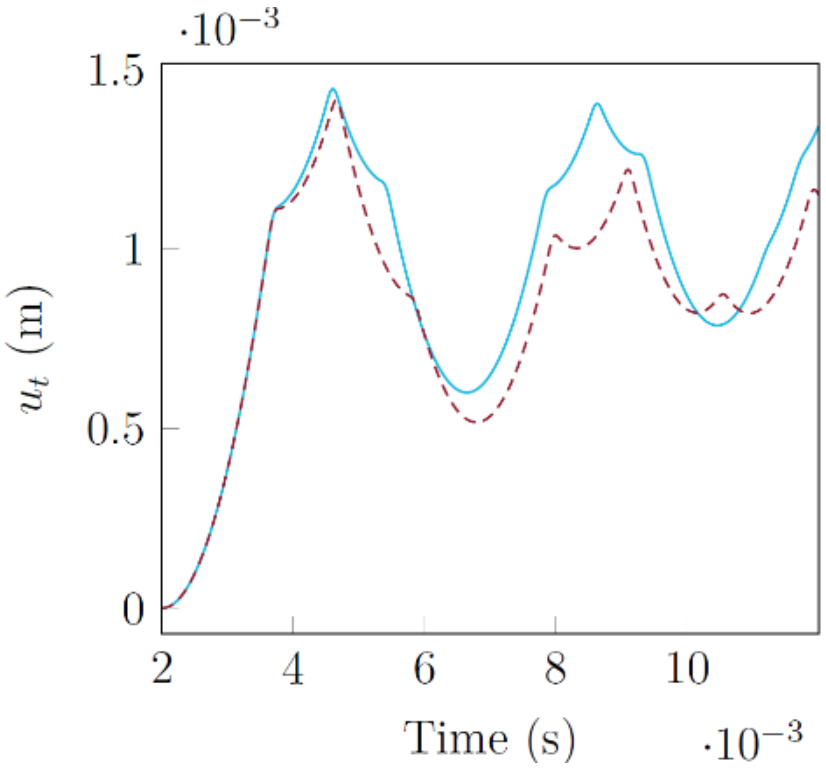

**a: Displacement of $I_{\text{disk}}$.**

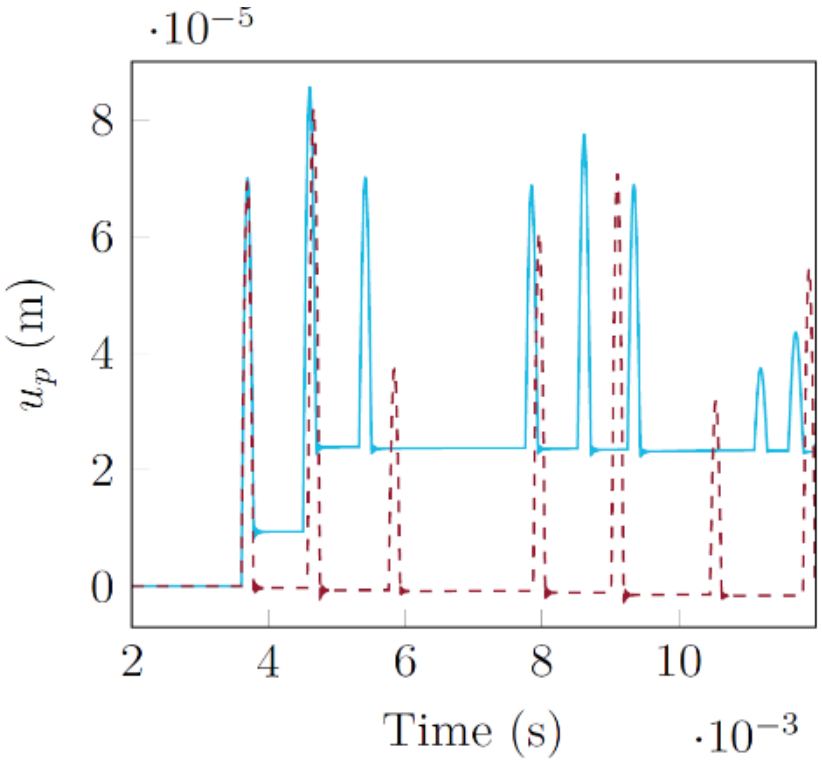

**b: Displacement of $I_{\text{pin}}$.**

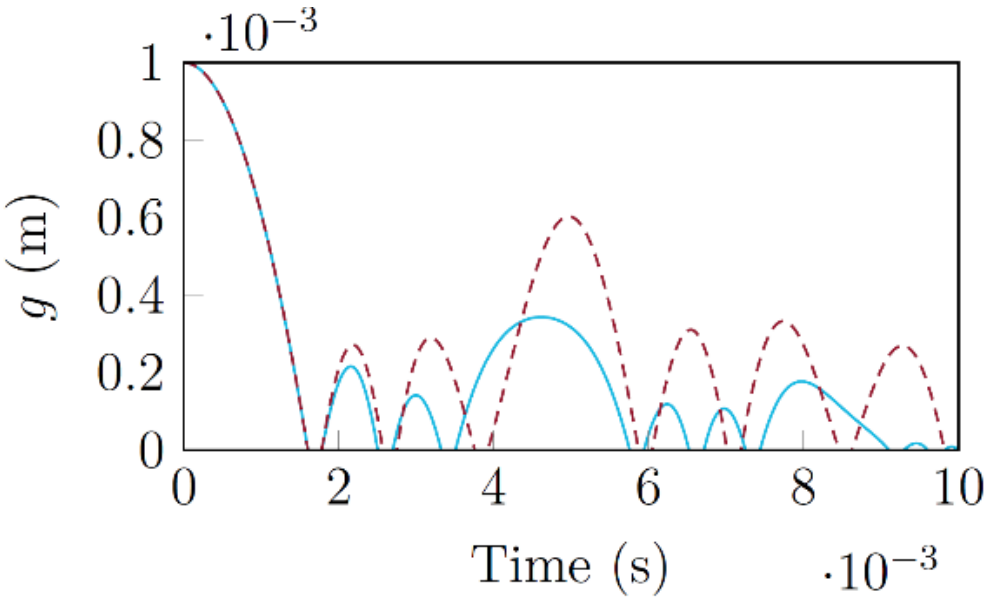

**c: Gap.**

**Figure 4: Displacements of $I_{\text{disk}}$ and $I_{\text{pin}}$ and evolution of the gap, ( - ) model 1, ( -- ) model 2.**

Results show that viscoplasticity has a negligible impact on the braking capacity of the system and the evolution of wear, hence these results are not provided for brevity. For the studied configuration, although the contact phases are shorter with model 2, this appears to be compensated by a greater reaction force compared to model 1. However, it is interesting to note that the total wear reached around $2.5.10^{-6}$ m at the end of the simulation. Therefore plasticity, as a mechanism of material shortening, is around nine times greater than the wear. From Eq. (5), viscoplasticity contributes to heat the pin by generating a heat flux $q_{\text{vp}}$ which is provided in Figure 5 (the scale has been chosen to match the one of Figure 6). This heat flux is compared with the input heat flux ($\alpha q_{\text{cont}}$) generated at the interface and displayed in Figure 6. The maximum contact heat flux is approximately $30$ kW whereas, at the same time, approximately $1.4$ kW is dissipated by plastic deformations. Thus, the contribution of viscoplasticity to pin’s heating is negligible compared to the heat flux resulting from interface rubbing. However, the input heat flux is lower with model 1 than with model 2 which affects the pin temperature.

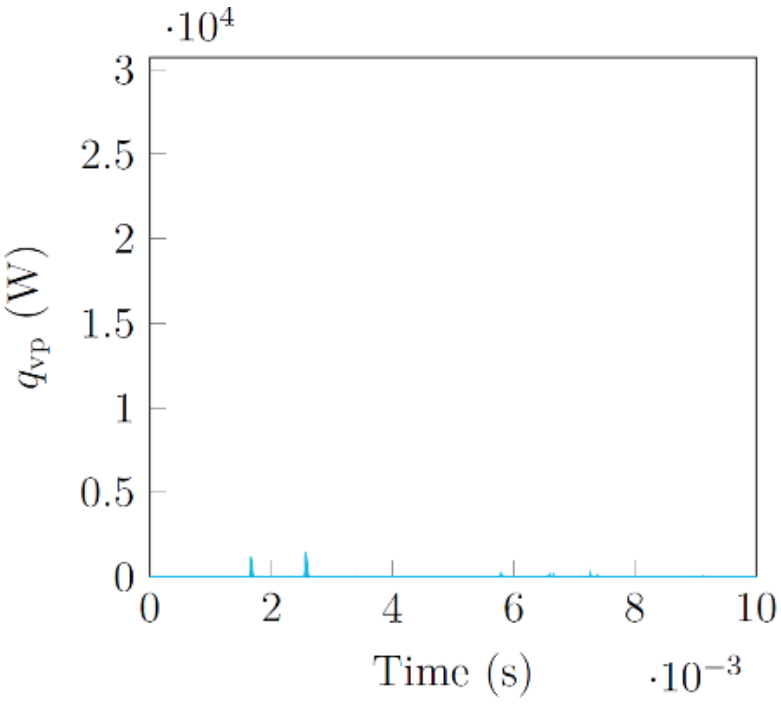

**Figure 5: Maximum heat dissipated by plasticity in the pin throughout the interaction. ( - ) model 1.**

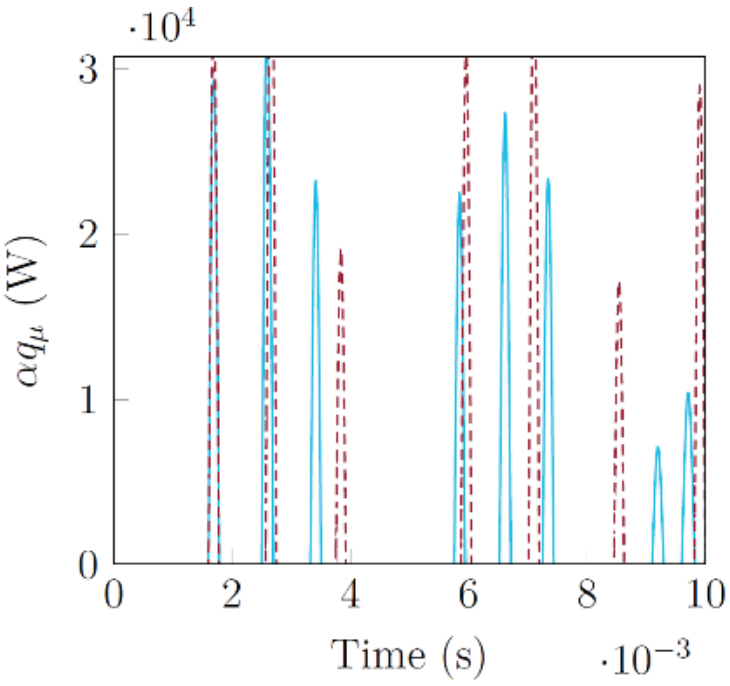

**Figure 6: contact heat flux in the pin throughout the interaction. ( - ) model 1, ( -- ) model 2.**

Indeed, as visible in Figure 7, which provides the temperature at $I_{\text{pin}}$ throughout the interaction, the highest temperatures are reached with model 2 and the maximum difference is $310$ K. This is due to viscoplasticity, which softens the contact in model 1 and thus leads to a lower generated friction heat flux.

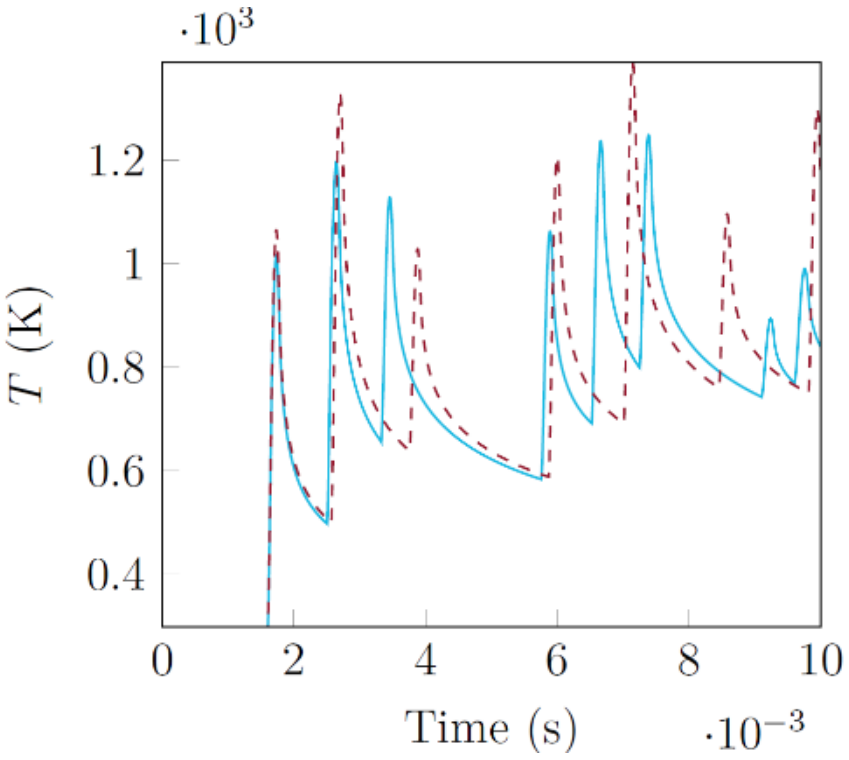

**Figure 7: Temperature at the pin’s surface $I_{\text{pin}}$ , ( - ) model 1, ( -- ) model 2.**

## CONCLUSION

In this paper, viscoplastic behavior is modeled using the Johnson-Cook constitutive model within an impact modeling framework. After validation through a Taylor test case, the complete methodology has been applied to a pin-disk configuration in order to investigate the influence of viscoplasticity on the transient interaction. Results, in the tested configuration, have shown that permanent shortening due to plastic strain is greater than the mechanical wear depth. Additionally, viscoplasticity significantly alters the system dynamics. Indeed, viscoplastic behavior occurs at the near surface region of the pin, dissipating the impact energy. As a result, the amplitudes of the disk oscillations decrease, leading to a reduction in contact force and a lower temperature distribution within the pin. However, results would benefit from a comparison against experimental data to confirm the representativeness and reliability of the methodology.

***Acknowledgement***: Funded by the European Union. Views and opinions expressed are however those of the author(s) only and do not necessarily reflect those of the European Union or the Clean Aviation Joint Undertaking. Neither the European Union nor the granting authority can be held responsible for them.